\documentclass[aps,prb,reprint,amsmath,amsfonts,amssymb,superscriptaddress]{revtex4-2}
\usepackage{graphicx}
\usepackage{braket}
\usepackage[colorlinks,urlcolor=blue,citecolor=blue,linkcolor=blue]{hyperref}

\begin{document}

\title{Dynamical freezing in static strongly interacting spin systems}

\author{Ling-Zhi Tang}\email{tanglz@stu.edu.cn}
\affiliation{Department of Physics, College of Science, Shantou University, Shantou, Guangdong 515063, China}

\author{Rui-Jie Chen}
\affiliation{Key Laboratory of Atomic and Subatomic Structure and Quantum Control (Ministry of Education), Guangdong Basic Research Center of Excellence for Structure and Fundamental Interactions of Matter, South China Normal University, Guangzhou 510006, China}

\author{Qi Xie}
\affiliation{Key Laboratory of Atomic and Subatomic Structure and Quantum Control (Ministry of Education), Guangdong Basic Research Center of Excellence for Structure and Fundamental Interactions of Matter, South China Normal University, Guangzhou 510006, China}

\author{Dan-Wei Zhang}\email{danweizhang@m.scnu.edu.cn}
\affiliation{Key Laboratory of Atomic and Subatomic Structure and Quantum Control (Ministry of Education), Guangdong Basic Research Center of Excellence for Structure and Fundamental Interactions of Matter, South China Normal University, Guangzhou 510006, China}
\affiliation{Guangdong-Hong Kong Joint Laboratory of Quantum Matter, Frontier Research Institute for Physics, School of Physics, South China Normal University, Guangzhou 510006, China}
\affiliation{Quantum Science Center of Guangdong-Hong Kong-Macao Greater Bay Area (Guangdong), Shenzhen 518045, China}

\begin{abstract}
Interacting quantum many-body systems typically thermalize and erase initial-state memory, making coherent control of their dynamics a central challenge. Here we uncover a type of dynamical freezing phenomenon in static, strongly interacting spin systems, in sharp contrast to the known emergent-symmetry-induced dynamical freezing in Floquet systems. A strong Ising interaction isolates two N\'eel states, and the coherent destruction of tunneling among virtual paths freezes their magnetization dynamics at a tunable field, where the doublet gap closes. For the one-dimensional transverse-field XXZ chain, we develop an effective perturbation theory on the freezing point and its scaling properties, compared with those determined from the doublet gap and frozen dynamics. Near the freezing point, we demonstrate that a sinc-like resonance in the time-averaged staggered magnetization sharpens with the integration time, enabling the dynamical-freezing-based sensing of local fields. Furthermore, we verify this dynamical freezing phenomenon under various spin Hamiltonians and in two dimensions. These results establish an interaction-assisted, time-independent route to freezing and controlling nonequilibrium quantum many-body dynamics.
\end{abstract}

\maketitle

\section{Introduction}
\label{sec:intro}

Coherent control of interacting quantum many-body systems is central to the quantum simulation and quantum technologies~\cite{Bloch2008,Georgescu2014,GrossBloch2017,Preskill2018,Degen2017,Zhang2018,Du2016,Tan2019,Mei2020,Qian2025,Xie2026}. While interactions enable collective control and metrological enhancements, they also drive relaxation and the erosion of initial-state memory, as formalized by the eigenstate thermalization hypothesis and extensive studies of nonequilibrium dynamics~\cite{Deutsch1991,Srednicki1994,Rigol2008,Polkovnikov2011,DAlessio2016,GogolinEisert2016,Kaufman2016}. A central challenge is therefore to identify regimes in which interacting systems evade thermalization and retain coherent memory of their initial state. A prominent example is many-body localization, in which strong disorder arrests transport and preserves local information~\cite{Abanin2019}. More recently, a family of disorder-free ergodicity-breaking mechanisms has attracted growing interest \cite{Turner2018,Scherg2021,Sala2020a,Khemani2020a,Moudgalya2021a,Zhang2020,JJWang2025,Tang2025,Tang2026DTC}, such as quantum many-body scars, kinetic constraints, and Hilbert-space fragmentation.

In periodically driven (Floquet) systems, it has been revealed that the dynamical freezing constitutes a prominent form of nonergodic dynamics: the response of an interacting system is strongly suppressed once the driving amplitude and period satisfy specific freezing conditions~\cite{Das2010,Bhattacharyya2012,Roy2015,HaldarDas2017,HaldarDas2022,Sarkar2026StateSelective}. Microscopically, at these freezing points the effective Floquet Hamiltonian develops emergent symmetries and conservation laws, which split the dynamics into decoupled symmetry sectors and thereby protect initial-state memory against thermalization~\cite{Haldar2021,Hart2022,Mukherjee2024}. Theoretical studies have further connected the dynamical freezing phenomenon to special resonances, scar points, and strong zero modes~\cite{Haldar2018,Haldar2021,Haldar2024,Mukherjee2024}. Experimentally, this driving-enabled dynamical freezing phenomenon has been observed in nuclear-magnetic-resonance quantum simulators~\cite{Hegde2014,Krithika2021}, Rydberg atom arrays~\cite{Sarkar2025Harmonic}, and a large ensemble of interacting nitrogen-vacancy spins~\cite{Lu2026}. Together, these advances establish Floquet dynamical freezing as a route for nonergodic dynamics and metrology in driven quantum many-body systems \cite{Lu2026}.

On the other hand, the coherent destruction of tunneling (CDT) provides an interference-based control principle in Floquet systems: coherent transitions are suppressed at specific values of the driving parameters~\cite{Dunlap1986,Grossmann1991,Kayanuma1994,Grifoni1998,Kohler2005}. Originally formulated for single-particle driven tunneling, the CDT has since been extended to interacting bosons and photonic Fock-space lattices~\cite{Gong2009,Longhi2011,Longhi2012,LonghiDellaValle2012}. Experimentally, the CDT has been demonstrated in driven optical lattices of Bose-Einstein condensates~\cite{Lignier2007,Kierig2008,Eckardt2009,Zenesini2009,Chen2011}, periodically curved optical waveguides~\cite{DellaValle2007}, and interacting photonic lattices~\cite{Mukherjee2016}. Despite their differences, both dynamical freezing and CDT have so far been understood primarily within time-periodically driving settings, where the analysis relies on effective Floquet Hamiltonians. Whether dynamical freezing and the CDT can occur in an entirely time-independent many-body Hamiltonian remains an open question.

In this work, we uncover a distinct type of dynamical freezing in static, strongly interacting spin-$1/2$ systems through the CDT between two N\'eel states. A strong Ising interaction isolates the N\'eel doublet, while spin-exchange and transverse-field terms generate an effective coupling whose signed virtual-path amplitudes sum to a closed form with a field-tunable zero. For the transverse-field XXZ chain in the strongly interacting regime, we develop an effective theory on the freezing points. Our perturbation analysis and numerical simulations of the magnetization dynamics reveal that the freezing point coincides with the closing of the doublet gap, and establish how the freezing field scales with the interaction strength and system size. Near the freezing point, we show that the diverging oscillation period produces a sinc-like resonance in the time-averaged staggered magnetization, which sharpens with the integration time, enabling the dynamical-freezing-based sensing of local fields. We demonstrate this freezing phenomenon in various spin Hamiltonians and even in two dimensions.

The rest of this paper is organized as follows. Section~\ref{sec:model} introduces the general static spin model and dynamical freezing mechanism. In Sec. \ref{sec:pert}, we present the perturbative and numerical studies of the freezing points and properties for the transverse-field XXZ chain. Section~\ref{sec:response} analyzes the freezing resonance and response for quantum sensing of local fields. In Sec. \ref{sec:othercase}, we numerically demonstrate the dynamical freezing in various spin Hamiltonians and in two dimensions. A brief conclusion is finally given in Sec. \ref{sec:conclusion}.

\section{Model and freezing mechanism}
\label{sec:model}

We consider a one-dimensional Heisenberg spin chain of length $L$ with open boundary conditions and external fields, described by the following time-independent Hamiltonian
\begin{equation}
\mathcal{H} = \mathcal{H}_{\mathrm{int}} + \mathcal{H}_{\mathrm{loc}} + \mathcal{H}_{\mathrm{ZZ}},
\label{eq:ham-general}
\end{equation}
with the three parts
\begin{align}
\mathcal{H}_{\mathrm{int}} &= J\sum_{j=1}^{L-1}\left(A\,\sigma_j^x\sigma_{j+1}^x + B\,\sigma_j^y\sigma_{j+1}^y\right),
\label{eq:hint}\\
\mathcal{H}_{\mathrm{loc}} &= h\sum_{j=1}^{L}\left(C\,\sigma_j^x + D\,\sigma_j^y\right),
\label{eq:hloc}\\
\mathcal{H}_{\mathrm{ZZ}} &= V\sum_{j=1}^{L-1}\sigma_j^z\sigma_{j+1}^z.
\label{eq:hzz}
\end{align}
Here $\sigma_j^\alpha$ $(\alpha=x,y,z)$ denotes the Pauli operators on site $j$; $J$, $h$, and $V$ set the energy scales of the spin-exchange, local-field, and Ising channels, respectively; while the dimensionless coefficients $\{A, B, C, D\}\in[0,1]$ select the microscopic forms of the spin exchange and local fields. Throughout this paper we work in the strong-interaction regime $J/V\ll1$, and set $J=\hbar=1$ ($\hbar/J=1$) as the energy (time) unit. 

\begin{figure*}[htbp]
	\centering
	\includegraphics[width=0.9\textwidth]{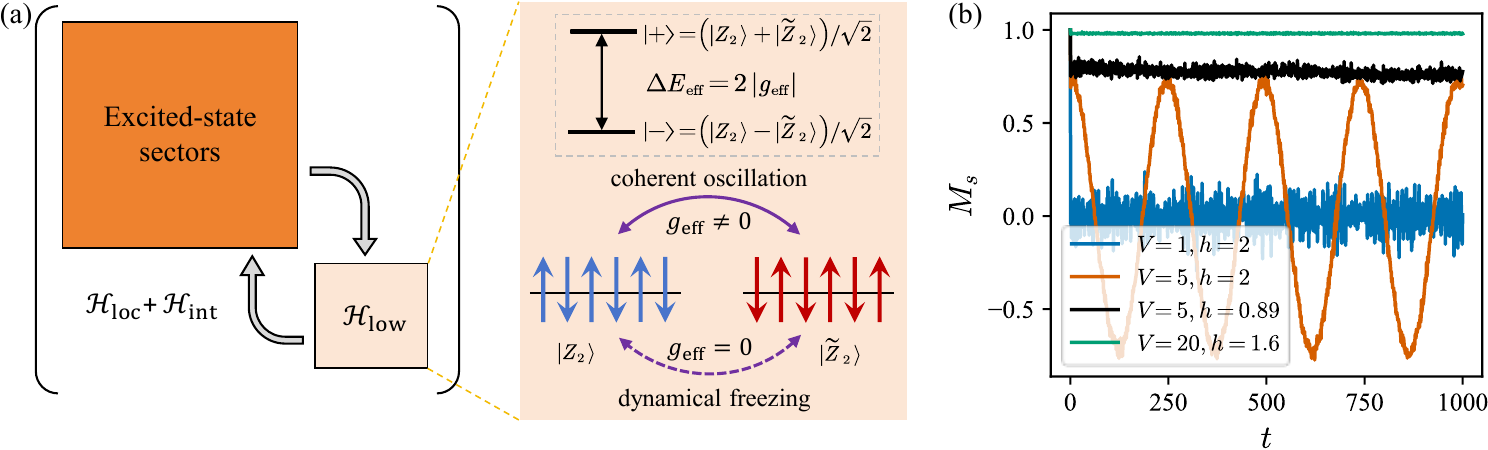} 
	\caption{Interaction-assisted dynamical freezing: physical mechanism and dynamical signatures. (a) Schematic of the freezing mechanism. A strong Ising interaction isolates the low-energy subspace $\mathcal{H}_{\mathrm{low}}$, spanned by the two N\'eel states $\ket{Z_2}$ and $\ket{\widetilde{Z}_2}$, from the excited-state sectors.
		Virtual excursions into these sectors, mediated by $\mathcal{H}_{\mathrm{int}}=A\sigma^x\sigma^x+B\sigma^y\sigma^y$ and $\mathcal{H}_{\mathrm{loc}}=C\sigma^x+D\sigma^y$, generate an effective coupling $g_{\mathrm{eff}}$ between the two N\'eel states, which are not directly coupled.
	A finite $g_{\mathrm{eff}}$ produces the coherent oscillation, whereas $g_{\mathrm{eff}}=0$ suppresses the tunneling and then freezes the dynamics. Two eigenstates $\ket{\pm}$ of $\mathcal{H}_{\mathrm{low}}$ are split by $\Delta E_{\mathrm{eff}}=2|g_{\mathrm{eff}}|$, such that the dynamical freezing is accompanied by the effective gap closing, acting as the spectral character. (b) Time evolution of the staggered magnetization $M_s$ from the N\'eel initial state in the transverse-field XXZ chain ($L=12$, $J=1$), for parameters $(V,h)=(1,2)$, $(5,2)$, $(5,0.89)$, and $(20,1.6)$.}
	\label{fig:cdt-mechanism}
\end{figure*}

The physical mechanism underlying dynamical freezing in this system is illustrated schematically in Fig.~\ref{fig:cdt-mechanism}(a). Strong interactions isolate the N\'eel doublet $\ket{Z_2}=\ket{\uparrow\downarrow\uparrow\downarrow\cdots}$ and $\ket{\widetilde{Z}_2}=\ket{\downarrow\uparrow\downarrow\uparrow\cdots}$, which are degenerate ground states of $\mathcal{H}_{\mathrm{ZZ}}$.
Flipping any subset of spins creates domain boundaries, each of which converts a bond from $-V$ to $+V$, such that generic configurations are separated from the N\'eel doublet by energy detunings of order $2V$ or larger. The low-energy subspace $\mathcal{H}_{\mathrm{low}}$ spanned by the N\'eel doublet is therefore coupled to the excited-state sectors only virtually, through $\mathcal{H}_{\mathrm{int}}$ and $\mathcal{H}_{\mathrm{loc}}$, while the two N\'eel states themselves are not coupled directly. Within this low-energy subspace, we can parameterize the effective Hamiltonian as
\begin{equation}
\mathcal{H}_{\mathrm{low}} = E_{\mathrm{d}} + g_{\mathrm{eff}}\left(\ket{Z_2}\!\bra{\widetilde{Z}_2} + \ket{\widetilde{Z}_2}\!\bra{Z_2}\right),
\label{eq:heff}
\end{equation}
where $E_{\mathrm{d}}$ is the common diagonal energy of the two N\'eel doublet, and $g_{\mathrm{eff}}$ is their effective tunneling matrix element generated by virtual excursions into the excited-state sectors. Its eigenstates are given by 
\begin{equation}
\ket{\pm}=\frac{\ket{Z_2}\pm\ket{\widetilde{Z}_2}}{\sqrt2},
\label{eq:doublet-eigenstates}
\end{equation}
with corresponding eigenenergies $E_\pm^{\mathrm{eff}}=E_{\mathrm{d}}\pm g_{\mathrm{eff}}$. Thus, the effective energy splitting is 
\begin{equation}
\Delta E_{\mathrm{eff}} = 2|g_{\mathrm{eff}}|.
\label{eq:gap}
\end{equation}
Within this effective description, the dynamics are governed entirely by $g_{\mathrm{eff}}$.
A finite coupling, generated indirectly through virtual excursions into the excited-state sectors, produces coherent oscillations between the two N\'eel doublet.
If the signed amplitudes of the contributing virtual paths cancel at a specific value of the control parameter, $g_{\mathrm{eff}}=0$, the oscillation period diverges and the dynamics freezes; equivalently, the gap $\Delta E_{\mathrm{eff}}$ closes and the two lowest-lying levels become degenerate.
As we show in Sec.~\ref{sec:pert}, the virtual paths fall into multiple classes with alternating signs, whose coherent sum can be tuned to a CDT point by the transverse field.

To make the mechanism concrete and computationally tractable, we now specialize the general model of Eq.~\eqref{eq:ham-general} to the transverse-field quantum XXZ spin chain by setting the parameters $A=B=C=1$ and $D=0$:
\begin{equation}
H = J\sum_{j=1}^{L-1}\left(\sigma_j^x\sigma_{j+1}^x+\sigma_j^y\sigma_{j+1}^y\right)
+ V\sum_{j=1}^{L-1}\sigma_j^z\sigma_{j+1}^z
+ h\sum_{j=1}^{L}\sigma_j^x .
\label{eq:ham-xxz}
\end{equation}
We consider the initial state as the N\'eel state $\ket{\psi(0)}=\ket{Z_2}$.
The time evolution of the quantum state is given by $\ket{\psi(t)}=e^{-iHt}\ket{\psi(0)}$ under the static Hamiltonian $H$. The dynamics is monitored through the staggered magnetization
\begin{equation}
M_s(t) = \frac{1}{L}\sum_{j=1}^{L}(-1)^{j+1}\,\langle\psi(t)|\sigma_j^z|\psi(t)\rangle.
\label{eq:ms}
\end{equation}
Under the low-energy two-state description [see Eq.~\eqref{eq:heff}], the evolution from $\ket{Z_2}$ gives rise to the staggered magnetization
\begin{equation}
M_s(t)=\cos(2g_{\mathrm{eff}}t).
\label{eq:ms-rabi}
\end{equation}
This leads to the Rabi-like oscillation of the staggered magnetization with the period $\tau=\pi/|g_{\mathrm{eff}}|=2\pi/\Delta E_{\mathrm{eff}}$.

The dynamical freezing under this mechanism is directly visible from the time evolution of the staggered magnetization $M_s(t)$ obtained by the exact diagonalization (ED) method for $L=12$, as shown in Fig.~\ref{fig:cdt-mechanism}(b).
In the weak Ising interaction regime ($V=1$, $h=2$), $M_s(t)$ quickly drops and fluctuates around zero, consistent with the thermalization dynamics. Increasing the Ising interaction at the same field ($V=5$, $h=2$) restores coherent Rabi-like oscillations between the two N\'eel doublet, whose frequency is set by $2|g_{\mathrm{eff}}|$.
Tuning the local field toward the freezing point ($V=5$, $h=0.89$) suppresses these oscillations, but the long-time result of $M_s$ remains pinned below unity. At this moderate interaction strength, the low-energy subspace is not well isolated, so part of the initial-state amplitude leaks into the excited-state sectors and reduces the staggered magnetization. Increasing the interaction up to $V=20$ strengthens the subspace isolation and suppresses this leakage, and the magnetization stays close to its initial value over the entire evolution at the corresponding freezing point ($h=1.6$). These traces illustrate how tuning the static external $h$ at strong $V$ turns the coherent doublet tunneling off. In Sec.~\ref{sec:pert}, we derive the expression of the freezing conditions. In Sec.~\ref{sec:othercase}, we show that this mechanism of dynamical freezing also applies to other choices of Hamiltonian parameters $\{A,B,C,D\}$ and to the two-dimensional XXZ model.

\section{Perturbative and numerical calculations of freezing points}
\label{sec:pert}

We now derive the effective coupling of the transverse-field XXZ model in the strongly interacting regime.
We take the strong Ising term in Eq.~\eqref{eq:ham-xxz} as the unperturbed Hamiltonian, which has the degenerate N\'eel ground states, and treat the spin-exchange and transverse-field terms as perturbations. For $|J|,|h|\ll V$, the coupling between $\ket{Z_2}$ and $\ket{\widetilde{Z}_2}$ is generated perturbatively through virtual excursions into the excited-state sectors. All analytical results below assume the Pauli-operator convention, even $L$, and open boundary conditions.

\begin{figure}[t]
	\centering
	\includegraphics[width=0.47\textwidth]{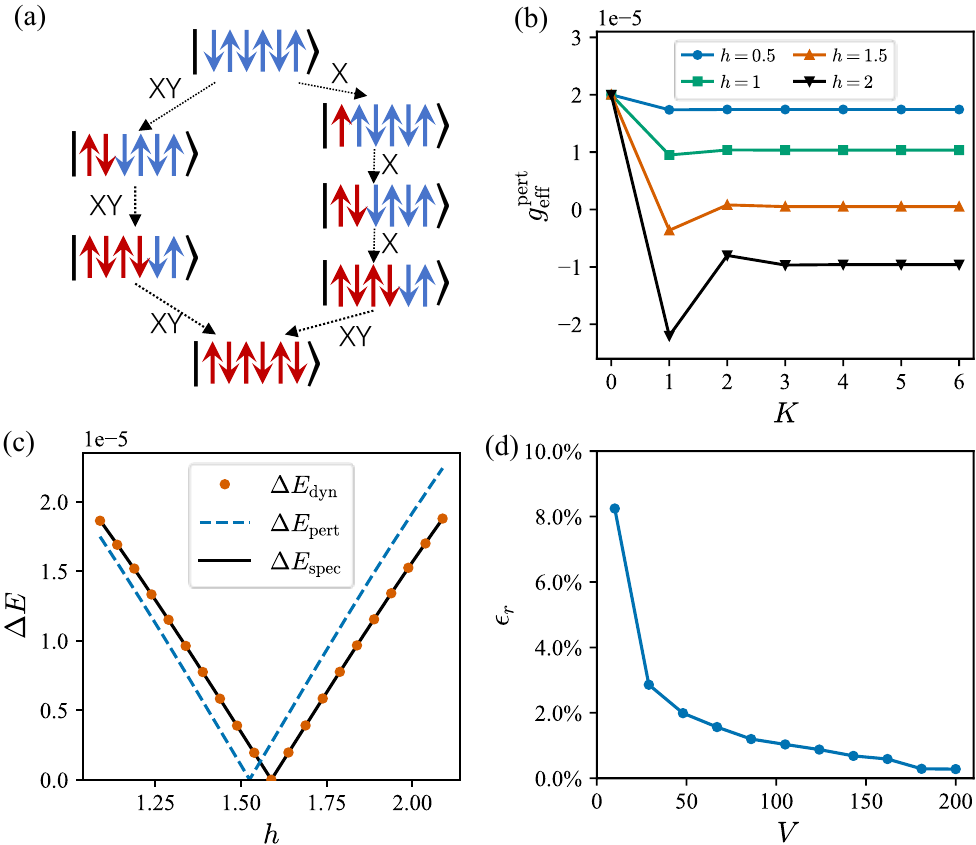} 
	\caption{Perturbative analysis of the dynamical freezing in the transverse-field XXZ chain.
		(a) Representative shortest virtual paths connecting the N\'eel states for $L=6$: a pure-exchange path containing three XY operations ($k=0$, left) and a mixed path containing two transverse-field spin flips ($X$) and two XY operations ($k=1$, right).
		Red arrows mark spins flipped relative to the initial N\'eel configuration.
		(b) Truncated perturbative coupling $g_{\mathrm{eff}}^{\mathrm{pert}}$ versus the largest path-class order $K$ for various $h$ under fixed $L=12$ and $V=20$.
		(c) Three types of gaps $\Delta E_{\mathrm{dyn}}$, $\Delta E_{\mathrm{pert}}$, and $\Delta E_{\mathrm{spec}}$ as functions of $h$ for fixed $L=12$ and $V=20$.
		(d) Relative error $\epsilon_r$ between the perturbative and spectral freezing points as a function of $V$ for $L=12$.}
	\label{fig:dynamics-and-gap}
\end{figure}

To connect $\ket{Z_2}$ to $\ket{\widetilde{Z}_2}$, every spin of the chain must be flipped an odd number of times.
In the shortest paths, which dominate the lowest non-vanishing order, each site is flipped exactly once: a path consists of $n_J$ nearest-neighbor XY exchanges, each flipping two adjacent sites with matrix element $2J$, and $n_h$ single-spin flips generated by the transverse field with the matrix element $h$, subject to $2n_J+n_h=L$.
For even $L=2m$, $n_h$ must also be even, denoted as $n_h=2k$. Thus, one has $n_J=m-k$ with $k=0,1,\ldots,m$. Here the integer $k$ labels distinct path classes, ranging from the pure-exchange class ($k=0$) to the pure-spin-flip class ($k=m$). Figure~\ref{fig:dynamics-and-gap}(a) illustrates two representative shortest paths for the spin chain of $L=6$. The path on the left consists of three XY-exchange operations and therefore belongs to the pure-exchange class $k=0$. The mixed path on the right contains two transverse-field spin flips ($X$) and two XY-exchange operations, corresponding to the case of $k=1$. Red arrows mark spins flipped relative to the initial N\'eel configuration.

An intermediate configuration along a path is conveniently labeled by the set $S$ of sites flipped relative to $\ket{Z_2}$. Its excitation energy is fixed by the number of domain boundaries as 
\begin{equation}
E(S)-E_0=2V\,b(S),
\label{eq:denominator}
\end{equation}
where $E_0$ is the ground-state energy, $b(S)=\sum_{j=1}^{L-1}\bigl|s_j-s_{j+1}\bigr|$ with $s_j=1$ and $0$ for flipped and unflipped sites, respectively. Here each boundary between flipped and unflipped regions converts one Ising bond from $-V$ to $+V$. Using the high-order matrix-element formula of degenerate perturbation theory~\cite{Kato1949,Bravyi2011}, a path $\mathcal{P}$ of class $k$ with intermediate sets $S_1,\ldots,S_{m+k-1}$ contributes the amplitude
\begin{equation}
\begin{aligned}
A_{\mathcal{P}}
=\frac{(2J)^{m-k}h^{2k}}{\prod_{r=1}^{m+k-1}\bigl[E_0-E(S_r)\bigr]}.
\end{aligned}
\label{eq:amplitude}
\end{equation}
Note that the amplitude of each path is fixed by two distinct ingredients: the operator sequence gives the numerator $(2J)^{m-k}h^{2k}$, while the sequence of intermediate domain-wall configurations determines the energy denominators. For each $k$-class, enumerating all shortest paths and coherently summing their signed amplitudes yields a single class contribution, and the binomial coefficient below records this path enumeration. For general even $L=2m$, summing the amplitude in Eq. (\ref{eq:amplitude}) gives the closed form of the effective coupling strength 
\begin{equation}
\begin{aligned}
g_{\mathrm{eff}}^{\mathrm{pert}}(K) &= \sum_{\mathcal{P}\,:\,k\leq K}A_{\mathcal{P}}
=\frac{(-1)^{m-1}J^m}{V^{m-1}}\sum_{k=0}^{K} P_{m,k}(x).
\end{aligned}
\label{eq:geff-general}
\end{equation}
Here $K$ denotes the maximum retained order, i.e., the largest path-class index included in the sum ($0\leq K\leq m$), $x\equiv h^2/(JV)$, and $P_{m,k}(x)$ is given by 
\begin{equation}
	P_{m,k}(x)=(-1)^k2^{m-k}\binom{m+k}{2k}x^k.
\end{equation}
Beyond the lowest path classes, increasing $k$ adds a virtual-step energy denominator and a factor $h^2/(JV)$, causing successive contributions to decrease rapidly. Consequently, $g_{\mathrm{eff}}^{\mathrm{pert}}$ converges rapidly with increasing $K$ for given system parameters. Figure~\ref{fig:dynamics-and-gap}(b) demonstrates this convergence at $L=12$ and $V=20$ for various values of $h$. Despite substantial low-order changes and sign reversals, all four curves stabilize for $K\gtrsim3$, indicating that our perturbative calculations converge quickly even for the small number of included path classes.

\begin{figure}[t]
	\centering
	\includegraphics[width=0.47\textwidth]{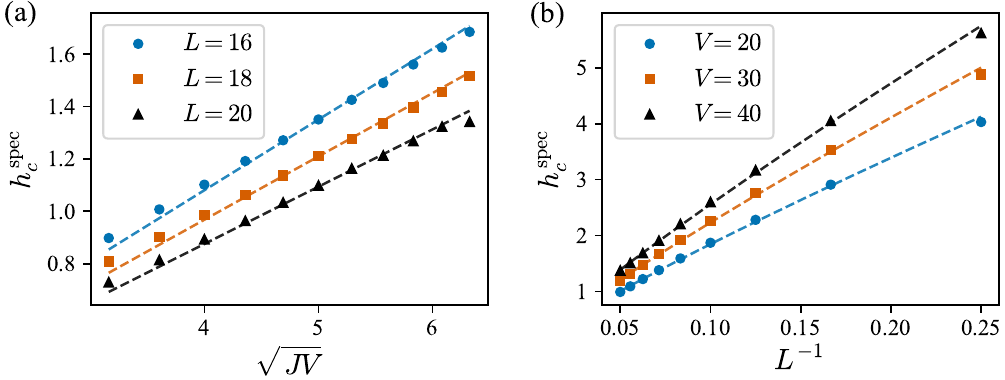}
	\caption{Interaction and system-size dependence of the spectral freezing field strength $h_c^{\mathrm{spec}}$.
	(a) Symbols show $h_c^{\mathrm{spec}}$ as a function of $\sqrt{JV}$ for $L=16$, $18$, and $20$; dashed lines are fits to $h_c^{\mathrm{spec}}\sim\sqrt{JV}$.
	(b) Symbols show $h_c^{\mathrm{spec}}$ as a function of $L^{-1}$ for $V=20$, $30$, and $40$; dashed curves are power-law fits to $h_c^{\mathrm{spec}}\sim L^{-\beta}$ with $\beta\approx0.88$.
}
	\label{fig:freezing-field-scaling}
\end{figure}

To test the validity of the converged perturbative result, we compare its predicted doublet splitting with two independently extracted gaps. Within the two-state description, the perturbative gap follows directly from the effective coupling in Eq.~\eqref{eq:geff-general}:
\begin{equation}
\Delta E_{\mathrm{pert}}=2\bigl|g_{\mathrm{eff}}^{\mathrm{pert}}(K=m)\bigr|.
\label{eq:depet}
\end{equation}
For comparison with the dynamical results, we extract the doublet splitting from the period of the two-state oscillation $\tau$ in Eq.~\eqref{eq:ms-rabi}, which is defined as the dynamical gap  
\begin{equation}
\Delta E_{\mathrm{dyn}}=\frac{2\pi}{\tau}.
\label{eq:dedyn}
\end{equation}
We also calculate the spectral gap from the ED calculation of the full spin Hamiltonian in Eq.~\eqref{eq:ham-xxz}
\begin{equation}
\Delta E_{\mathrm{spec}}=E_1-E_0,
\end{equation}
where $E_0$ and $E_1$ are the ground- and first-excited-state energies of the full Hamiltonian. In the strong-interaction regime, these two states form the low-energy doublet with dominant weights on the two N\'eel states. Figure~\ref{fig:dynamics-and-gap}(c) compares $\Delta E_{\mathrm{pert}}$, $\Delta E_{\mathrm{spec}}$, and $\Delta E_{\mathrm{dyn}}$. The dynamical and spectral gaps agree closely, whereas the perturbative gap exhibits a small but discernible deviation. Nevertheless, all three gaps show the same overall suppression and close at nearby fields. The perturbative freezing point of the local field $h_c^{\mathrm{pert}}$ and the spectral freezing field $h_c^{\mathrm{spec}}$, defined respectively by the closing of $\Delta E_{\mathrm{pert}}$ and $\Delta E_{\mathrm{spec}}$, are therefore close to each other, with the residual difference arising from higher-order corrections for finite Ising interaction strength $V$. To further confirm the origin of this discrepancy between $h_c^{\mathrm{pert}}$ and $h_c^{\mathrm{spec}}$, we define the relative error $\epsilon_r=
\left|h_c^{\mathrm{pert}}-h_c^{\mathrm{spec}}\right|/
h_c^{\mathrm{spec}}$, and show the numerical result of $\epsilon_r$ versus $V$ for $L=12$ in Fig.~\ref{fig:dynamics-and-gap}(d). We can see that $\epsilon_r$ decreases with increasing $V$ and becomes negligible ($\epsilon_r\lesssim1\% $) in the large $V$ limit ($V\gtrsim100$).

We can take the perturbative analysis to study the parameter dependence of the freezing point. The generating function of the complete sum $\sum_{k=0}^{m}P_{m,k}(x)$ in Eq.~\eqref{eq:geff-general} yields
\begin{equation}
\sum_{k=0}^{m}P_{m,k}(x)=2^m\frac{\cos[(m+1/2)\theta]}{\cos(\theta/2)}
\label{eq:pmm-trigonometric}
\end{equation}
with $\cos\theta\equiv1-x/4=1-h^2/(4JV)$. The first zero of this sum encountered as $h$ increases from zero occurs at $\theta_c=\pi/(2m+1)=\pi/(L+1)$. Thus, we can obtain the freezing point at $h=h_c^{\mathrm{pert}}$ in the perturbative analysis:
\begin{equation}
h_c^{\mathrm{pert}}=\sqrt{8JV}\sin\!\left[\frac{\pi}{2(L+1)}\right]
\approx\frac{\sqrt2\,\pi\sqrt{JV}}{L},
\label{eq:hc-pert-scaling}
\end{equation}
where $L\gg1$ is taken. The complete shortest-path approximation therefore predicts $h_c^{\mathrm{pert}}\propto\sqrt{JV}$ at fixed $L$ and an asymptotic size exponent $\beta_{\mathrm{pert}}=1$.
The numerical data obtained from the ED in Fig.~\ref{fig:freezing-field-scaling} support the predicted interaction scaling and reveal finite-size corrections to the size dependence. For fixed $L$, $h_c^{\mathrm{spec}}$ grows approximately as $\sqrt{JV}$, as shown in Fig.~\ref{fig:freezing-field-scaling}(a). For fixed $V$, power-law fits over the accessible sizes give $h_c^{\mathrm{spec}}\sim L^{-\beta}$ for the system size up to $L=20$ in our ED calculations, with an effective exponent $\beta\approx0.88$, as shown in Fig.~\ref{fig:freezing-field-scaling}(b). Its deviation from $\beta_{\mathrm{pert}}=1$ for $L\gg1$ quantifies the finite-size corrections to the asymptotic scaling.

\section{Freezing-based sensing}
\label{sec:response}

At the freezing field, the oscillations between the two N\'eel states are suppressed as the effective coupling $g_{\mathrm{eff}}$ between them vanishes with the doublet gap closing. Moving $h$ away from this freezing point restores a finite coupling and gap, allowing the oscillations to resume. These sharp spectral and response features in the dynamical freezing provide potential applications for enhancing quantum sensing \cite{Lu2026}. In this section, we demonstrate the local field sensing based on the dynamical freezing in the static XXZ spin chain. 

\begin{figure}[t]
	\centering
	\includegraphics[width=0.47\textwidth]{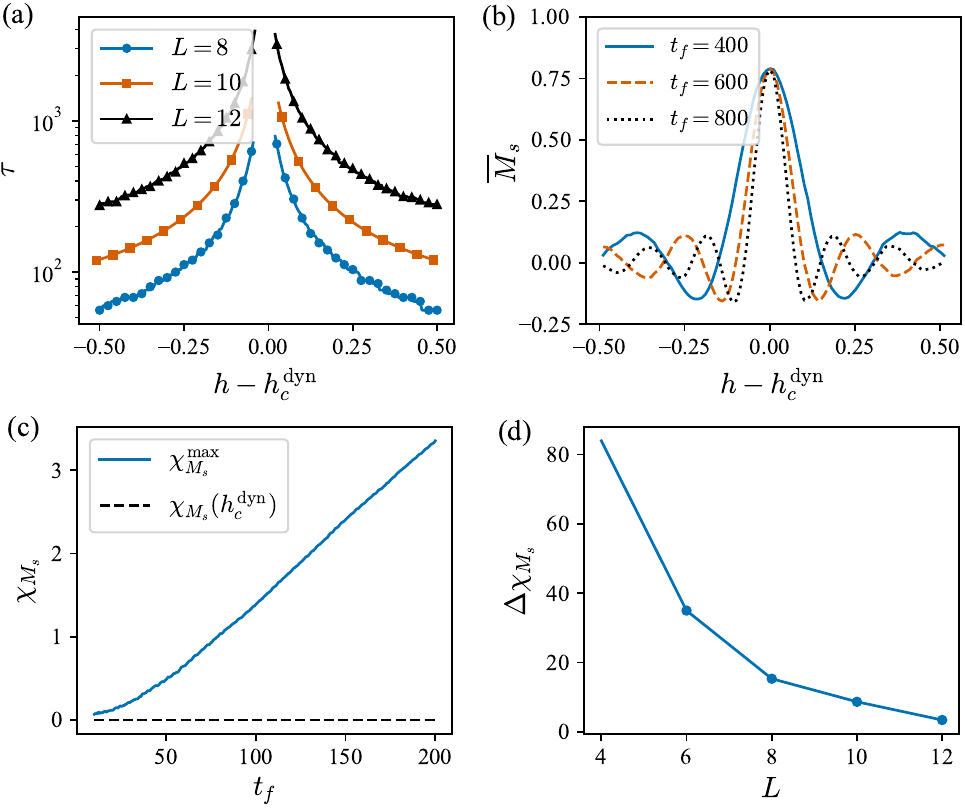}
	\caption{Dynamical response near the freezing field $h_c^{\mathrm{dyn}}$ ($J=1$ and $V=5$ in all panels).
		(a) Rabi-like oscillation period $\tau$ as a function of the offset $h-h_c^{\mathrm{dyn}}$ for $L=8$, $10$, and $12$.
		(b) Time-averaged staggered magnetization $\overline{M}_s$ versus $h-h_c^{\mathrm{dyn}}$ for $L=12$ and integration times $t_f=400$, $600$, and $800$.
		(c) Maximum slope $\chi_{M_s}^{\max}$ (blue solid curve) and freezing-point slope $\chi_{M_s}(h_c^{\mathrm{dyn}})$ (black dashed line) as functions of $t_f$ for $L=12$.
		(d) Slope difference $\Delta\chi_{M_s}=\chi_{M_s}^{\max}-\chi_{M_s}(h_c^{\mathrm{dyn}})$ at $t_f=200$ as a function of $L$.}
	\label{fig:freezing-response}
\end{figure}

In our real-time simulations, we study how the oscillation period and finite-time magnetization respond to changes of the external field strength $h$ near the freezing point $h_c^{\mathrm{dyn}}$.  
Here $h_c^{\mathrm{dyn}}$ is defined by the divergence of the oscillation period $\tau$ (equivalently, $\Delta E_{\mathrm{dyn}}=2\pi/\tau\to0$). Note that within our numerical resolution, $\tau$ is extracted directly from the full-model exact dynamics, and $h_c^{\mathrm{dyn}}$ coincides with the spectral freezing field $h_c^{\mathrm{spec}}$ [see Fig.~\ref{fig:dynamics-and-gap}(c)]. Let $\delta h=h-h_c^{\mathrm{dyn}}$ denote the offset from the dynamical freezing point. Figure~\ref{fig:freezing-response}(a) shows that $\tau$ increases sharply as the freezing point is approached for different system sizes. For fixed offset, the timescale of $\tau$ also grows rapidly with the system size, consistent with the exponential growth over the accessible sizes. In practical experiments, one can take the time-averaged staggered magnetization $\overline{M}_s$ to characterize the dynamical response:
\begin{equation}
\overline{M}_s=\frac{1}{t_f}\int_0^{t_f}M_s(t)\,dt,
\end{equation}
where $t_f$ denotes the final time of the sensing. The same freezing condition produces a resonance in the time-averaged staggered magnetization. For the ideal two-state dynamics, Eq.~\eqref{eq:ms-rabi} leads to expression of $\overline{M}_s$: 
\begin{equation}
\overline{M}_s
\approx\frac{\sin(2g_{\mathrm{eff}}t_f)}
{2g_{\mathrm{eff}}t_f}
=\operatorname{sinc}(2g_{\mathrm{eff}}t_f).
\label{eq:sinc-resonance}
\end{equation}
In exact numerics, the corresponding sinc-like resonance of $\overline{M}_s$ with respect to the offset $\delta h=h-h_c^{\mathrm{dyn}}$ is shown in Fig.~\ref{fig:freezing-response}(b) for $L=12$ and various values of $t_f$. As the final time increases, the central peak of $\overline{M}_s$ at $h=h_c^{\mathrm{dyn}}$ becomes narrower and its flanks become steeper, which provides a dynamical-freezing-based sensing of local fields.

To quantify the parameter sensitivity near the freezing point, we take the response slope of $\overline{M}_s(h)$ for given $t_f$ as 
\begin{equation}
\chi_{M_s}(h)=\frac{\partial\overline{M}_s(h)}{\partial h},
\end{equation}
and its maximum magnitude 
\begin{equation}
\chi_{M_s}^{\max}=\max_h\left[|\chi_{M_s}(h)|\right].
\end{equation}
For the sinc-line shape response, we have $\chi_{M_s}^{\max}\propto t_f$ at the optimal working point (the maximum-slope point) for fixed $L$, whereas the evenness of the resonance implies $\chi_{M_s}(h_c^{\mathrm{dyn}})=0$ at the freezing point.
Figure~\ref{fig:freezing-response}(c) shows approximately linear growth of $\chi_{M_s}^{\max}$ with the sensing time $t_f$ for $L=12$, together with the vanishing slope at the freezing point. Figure~\ref{fig:freezing-response}(d) shows the size dependence of the enhanced sensitivity $\Delta\chi_{M_s}\equiv\chi_{M_s}^{\max}-\chi_{M_s}(h_c^{\mathrm{dyn}})$ for fixed $t_f=200$.
Since $\chi_{M_s}(h_c^{\mathrm{dyn}})=0$, this quantity coincides with the maximum slope. We find the sensitivity based on the finite-time magnetization slope decreases with increasing system size in this system. This sensitivity reduction is due to the fact the field dependence of the high-order effective coupling becomes weaker with increasing $L$. It is distinct from the growth of $\tau$ with increasing $L$ [see Fig.~\ref{fig:freezing-response}(a)], which measures the inverse doublet gap. In realistic experiments with relatively few quantum spins (qubits), one can measure the magnetization spectroscopy and then operate at the maximum-slope point of the freezing resonance, where a small field variation produces a significant change in the averaged magnetization. The sharpening of the resonance and the associated growth of the maximum slope with the sensing time provide applications for quantum metrology.

\section{Freezing in other cases}
\label{sec:othercase}

\begin{figure}[t]
	\centering
	\includegraphics[width=0.48\textwidth]{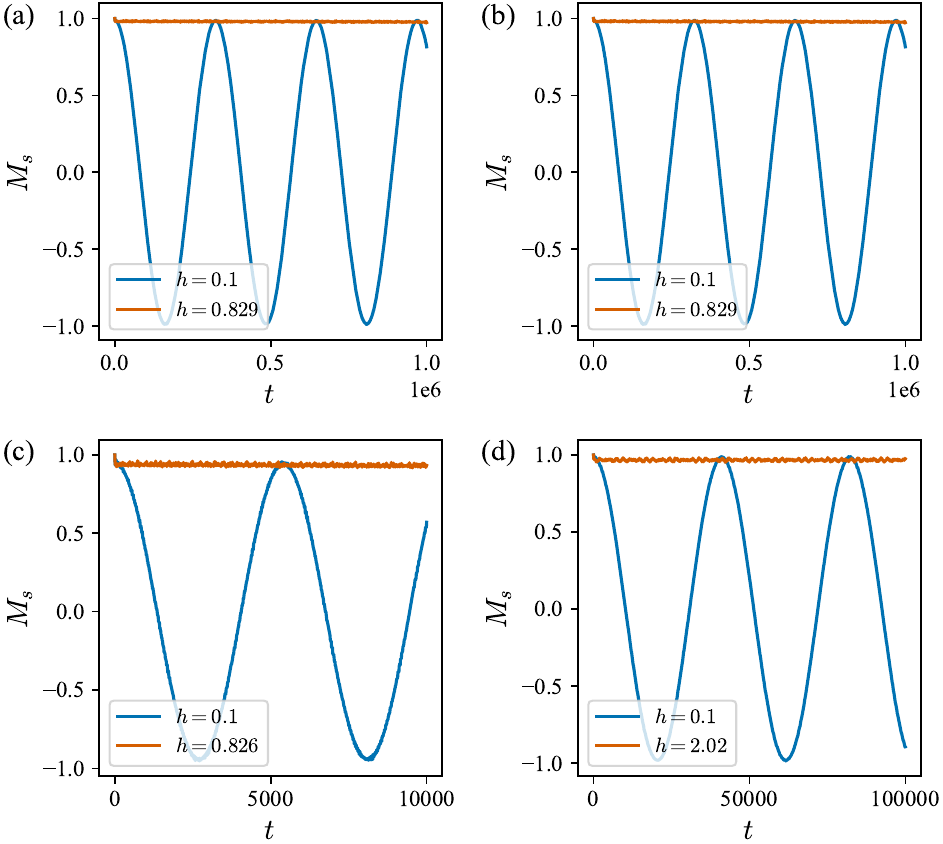}
	\caption{Generality of dynamical freezing in the general spin model and the two-dimensional XXZ model ($J=1$ and $V=10$ in all panels).
		(a) Time evolution of $M_s(h,t)$ from the N\'eel initial state for $L=12$, $(A,B,C,D)=(0,1,0,1)$, and $h=0.100$, $0.829$.
		(b) Same as (a), but for $(A,B,C,D)=(1,0,1,0)$.
		(c) Same as (a), but for $(A,B,C,D)=(1,1,1,1)$ and $h=0.100$, $0.826$.
		(d) Time evolution of $M_s(h,t)$ from the checkerboard N\'eel initial state in the square-lattice XXZ model with $L_x=3$, $L_y=4$, and $h=0.100$, $2.02$.}
	\label{fig:generalized-freezing}
\end{figure}

Although we focus on the transverse-field XXZ chain previously, here we illustrate the dynamical freezing in other cases with various coefficient choices in Eq.~\eqref{eq:ham-general}. Figures~\ref{fig:generalized-freezing}(a)--\ref{fig:generalized-freezing}(c) show three other representative spin chains: a chain with only the exchange $\sigma_j^y\sigma_{j+1}^y$ and the field $\sigma_j^y$, one with only $\sigma_j^x\sigma_{j+1}^x$ and $\sigma_j^x$, and one with the full exchange $\sigma_j^x\sigma_{j+1}^x+\sigma_j^y\sigma_{j+1}^y$ and field $\sigma_j^x+\sigma_j^y$, respectively. Each panel contrasts the oscillatory dynamics at a small field $h=0.1$ with the response at the respective freezing field, $h\simeq0.8291$ for the first two chains and $h\simeq0.8256$ for the third one. In all three cases, the long-time evolution of $M_s$ remains close to its initial value at the freezing field, demonstrating that dynamical freezing persists across distinct microscopic realizations of $\mathcal{H}_{\mathrm{int}}$ and $\mathcal{H}_{\mathrm{loc}}$.

To examine the extension beyond one dimension, we consider the two-dimensional transverse-field XXZ model of size $L_x\times L_y$,
\begin{equation}
H_{\mathrm{2D}}
=J\sum_{\langle\mathbf r,\mathbf r'\rangle}
\left(\sigma_{\mathbf r}^{x}\sigma_{\mathbf r'}^{x}
+\sigma_{\mathbf r}^{y}\sigma_{\mathbf r'}^{y}\right)
+V\sum_{\langle\mathbf r,\mathbf r'\rangle}
\sigma_{\mathbf r}^{z}\sigma_{\mathbf r'}^{z}
+h\sum_{\mathbf r}\sigma_{\mathbf r}^{x}.
\label{eq:ham-2d}
\end{equation}
Here $\mathbf r=(x,y)$ labels a lattice site and $\langle\mathbf r,\mathbf r'\rangle$ denotes a nearest-neighbor pair, with each pair counted once. We initialize the system in the checkerboard N\'eel state $\ket{Z_2^{\mathrm{2D}}}=\bigotimes_{x=1}^{L_x}\bigotimes_{y=1}^{L_y}\ket{(-1)^{x+y}}_{x,y}$, with $\ket{+1}\doteq\ket{\uparrow}$ and $\ket{-1}\doteq\ket{\downarrow}$.
The strong antiferromagnetic Ising interaction favors this configuration and its global spin-flip partner.  Figure~\ref{fig:generalized-freezing}(d) shows the oscillatory dynamics at $h=0.1$ and nearly frozen dynamics at $h\simeq2.021$ for the $3\times4$ system with $V=10$. This provides finite-size numerical evidence that interaction-assisted freezing also occurs with time-independent quantum spin Hamiltonians beyond one dimension.

\section{Conclusion}
\label{sec:conclusion}
In summary, we have uncovered the dynamical freezing phenomenon in static, strongly interacting spin systems through the CDT between two N\'eel states, with a tunable freezing field at which the doublet gap closes. We have presented  the effective theory on the freezing points and numerically confirmed its spectral origin and scaling properties for the transverse-field XXZ chain. We have demonstrated that the sinc-like magnetization resonance near the freezing point provides the freezing-based sensing of local fields. We have also shown that the freezing mechanism applies to various spin Hamiltonians and even extends to two dimensions. Our work establishes a time-independent route to freezing and controlling nonequilibrium quantum many-body dynamics, with implications in quantum metrology.

\begin{acknowledgments}
This work is supported by the Guangdong Basic and Applied Basic Research Foundation (Grant No. 2024B1515020018), the Science and Technology Program of Guangzhou (Grant No. 2024A04J3004), and the STU Scientific Research Initiation Grant (Grant No. NTF26041T).  
\end{acknowledgments}

\bibliography{reference}

\end{document}